\documentclass[a4paper,11pt]{article}

\usepackage[a4paper,margin=1in]{geometry}
\usepackage[utf8]{inputenc}
\usepackage[T1]{fontenc}
\usepackage{amsmath,amssymb,amsthm}
\usepackage{authblk}
\usepackage{graphicx}
\usepackage{float}
\usepackage{xcolor}
\usepackage[numbers,sort&compress]{natbib}
\usepackage{hyperref}

\newtheorem{theorem}{Theorem}
\newtheorem{corollary}{Corollary}
\newtheorem{lemma}{Lemma}
\theoremstyle{definition}

\theoremstyle{remark}

\newcommand{\probdef}[4]{%
	\medskip\par\noindent
	\textbf{\textsc{#1} \textsc{(#2)}}\par\nopagebreak\smallskip
	\noindent\begin{tabular}{@{}p{0.13\linewidth}p{0.83\linewidth}@{}}
		\textbf{Instance:}  & #3 \\[2pt]
		\textbf{Question:}  & #4
	\end{tabular}\par\medskip
}

\newcommand{\optprobdef}[4]{%
	\medskip\par\noindent
	\textbf{\textsc{#1} \textsc{(#2)}}\par\nopagebreak\smallskip
	\noindent\begin{tabular}{@{}p{0.13\linewidth}p{0.83\linewidth}@{}}
		\textbf{Instance:}  & #3 \\[2pt]
		\textbf{Problem:}  & #4
	\end{tabular}\par\medskip
}

\usepackage{tikz}

\newlength{\radiusone}
\newlength{\radiustwo}
\newlength{\radiustiny}

\tikzset{
	every node/.style={font=\bfseries, text=black},
	bnode/.style={circle,fill=black,draw=black,minimum size=5pt,inner sep=0pt},
	wnode/.style={circle,fill=white,draw=black,minimum size=5pt,inner sep=0pt},
	blueline/.style={thick,blue},
	redline/.style={thick,red},
	soledot/.style={circle,fill=black,inner sep=0pt,minimum size=\dimexpr2\radiusone\relax},
	soltwo/.style={circle,fill=black,inner sep=0pt,minimum size=\dimexpr2\radiustwo\relax},
	soltiny/.style={circle,fill=black,inner sep=0pt,minimum size=\dimexpr2\radiustiny\relax},
	holone/.style={circle,fill=white,draw=black,line width=0.5pt,inner sep=0pt,minimum size=\dimexpr2\radiusone\relax},
	holtwo/.style={circle,fill=white,draw=black,line width=0.5pt,inner sep=0pt,minimum size=\dimexpr2\radiustwo\relax}
}

\newcommand{\dist}{\operatorname{dist}}

\title{Complexity of Clearance-Constrained Geometric Matching}

\author[1]{D. Hasi\'{c}\thanks{Corresponding author. Emails: \texttt{damir.hasic@gmail.com}, \texttt{d.hasic@pmf.unsa.ba}. }}
\author[1]{A. Alihod\v{z}i\'{c}\thanks{Email: \texttt{adis.alihodzic@pmf.unsa.ba}.}}
\author[2]{D. Hasanspahi\'{c}\thanks{Email: \texttt{dhasanspa@gmail.com}.}}

\affil[1]{Department of Mathematics and Computer Science, Faculty of Science, University of Sarajevo, Zmaja od Bosne 33--35, 71000 Sarajevo, Bosnia and Herzegovina}
\affil[2]{Faculty of Civil Engineering, University of Sarajevo, Patriotske lige 30, 71000 Sarajevo, Bosnia and Herzegovina}

\date{}

\begin{document}
	
	\maketitle
	
	\begin{abstract}
		\begin{abstract}
Here we study the complexity of the problem of finding a clearance-constrained matching in geometric graphs. Clearance-constrained means that every two edges of the matching must be at a distance greater than a given constant. The motivation for this problem comes from various applications in air traffic management, agent and UAV path planning, and robotics, where objects at every moment must maintain a minimum distance in order to avoid collisions. We prove that deciding if there is a clearance-constrained perfect matching for various types of graphs is NP-complete. Parameterized by the size k of the matching, we obtain W[1]-complete and NP-complete problems. For the maximum cardinality version, we give a quasi-polynomial-time approximation scheme (QPTAS) in the plane. If every edge has length at most a constant multiple of the clearance, then there is a polynomial-time approximation scheme (PTAS) in $\mathbb{R}^d$, for a constant $d\ge 2$. 
\end{abstract}

	\end{abstract}
	
	
	% Optional highlights (not part of standard article class; remove for arXiv/preprint if unneeded)
	\section*{Highlights}
	\begin{itemize}
		\item Clearance-constrained perfect matching is NP-complete for every fixed dimension.
		\item Parameterized by the matching size $k$, the problem is W[1]-complete.
		\item The maximum-cardinality version admits a QPTAS in the plane and is not APX-hard.
	\end{itemize}
	
	% Main body
	\section{Introduction}
A matching for a graph $G=(V,E)$ is a set of edges $M\subseteq E$ such that no two edges of $M$ share a common vertex. This simple notion has been a source of many interesting and applicable problems, such as in stable matching markets, assignment and scheduling, computer vision and pattern recognition, bioinformatics and chemistry, networks and communications, etc. General graphs are not necessarily suitable for representing spatial relations that emerge in various applications, like robotics and motion planning, VLSI and PCB design, logistics and physical infrastructure, crane and port operations, UAV path planning, or air traffic management. Geometric graphs, where the position of each node and edge is defined in space, usually the plane,  are used for such applications. One of the foundational results is that of \cite{Atallah1985}, where it is proved that the problem of finding a non-crossing matching in the plane for $K_{n,n}$ with no three collinear points is in P. If we add an additional demand to this problem that the longest edge is minimal, we obtain an NP-complete problem, and it cannot be approximated within any
factor smaller than 1.277 unless $\mathrm{P}=\mathrm{NP}$, with
polynomial-time dynamic programs in special configurations \citep{Carlsson2015}. 
A non-crossing perfect matching in $K_{2n}$ minimizing the longest edge is NP-hard and does not admit a
PTAS. If the points are in convex position,  then it is solvable in $O(n^3)$ time   \citep{KarimAbu-Affash2014}.

In both general and geometric graphs,  edges do not have thickness. In motion planning, an assignment whose paths are pairwise non-crossing may still be in conflict once the moving objects have physical extent \citep{turpin2014}.  In order to model situations where thickness is relevant, the concept of \textit{$\mathcal{C}$-matching}  \citep{abrego2005, Abrego2009} was introduced, where $\mathcal{C}$ is a class of geometric objects, and every $C$ of  a matching $M\subseteq \mathcal{C}$ contains exactly two points of a given point set $P$, and every point of $P$ lies in at most one element of $M$. Such a matching is strong if no two elements of $M$ touch or intersect.  
Every planar point set of even size, where  no two points are on a common vertical or horizontal line, has  a perfect square-matching, while a perfect \emph{strong} square-matching need not exist \citep{Abrego2009}. This problem is also NP-hard \citep{Bereg2009}.
\citet{Caraballo2017} extend strong rectangle matching to two-colored point sets, proving NP-completeness of the perfect-matching decision problem in both the monochromatic and bichromatic settings and giving a 1/4-approximation for the maximization version of the problem.
\citet{Biniaz2018} study strong matchings in proximity graphs, where a pair of points forms an edge only if some empty homothet of a fixed convex shape has both points on its boundary, and give guaranteed strong matching sizes of $\lceil (n-1)/17 \rceil$ for diametral disks and $\lceil (n-1)/4 \rceil$ for axis-aligned squares.

In this paper, we are interested in  matchings $M$ in geometric graphs $G$ with $\dist(f,g)>e$ as a desired property for  $f,g\in M$ ($f\ne g$), where $\dist(f, g)$ represents the Euclidean distance between edges, defined by $\dist(f, g)  := \min\limits_{x\in f, y\in g}\lVert x-y\rVert_2$, and $\lVert .\rVert_2$ is the standard Euclidean norm. If trajectories, or some other geometric entities represented by graph edges, satisfy $\dist(f,g)>e$, then this means that there is no conflict between the entities, where $e>0$ is a  safety distance (\textbf{clearance}). We say that edges $f$ and $g$ are \textit{conflict-free}. 
We prove that certain variants of the problem of finding such a matching in a geometric graph  are NP-complete, W[1]-complete, and admit a QPTAS or a PTAS.

\begin{figure}
	\centering
	\includegraphics{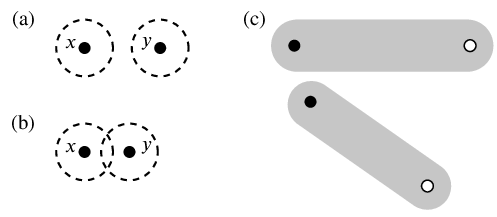}
	\caption{Safety distance.
		\textbf{(a)} If two objects are not in collision, then their safety circles/spheres do not touch or intersect.
		\textbf{(b)} Colliding objects have their safety circles/spheres touch or intersect. 
		\textbf{(c)} Safety capsules around straight-line paths.  
	}
	\label{fig:safety_distance}
\end{figure}

For $e=0$, our problem on $K_{n,n}$ degenerates into the non-crossing matching problem in the plane given in \cite{Atallah1985}. In this way, we establish a conflict  boundary: for $e=0$, the problem is in P, while for $e>0$ the problem is NP-complete.

By $x(t)$ and $y(t)$ we denote the positions of the moving objects at  moment $t$. If we wish to avoid collision between the objects, then $\|x(t)-y(t)\|_2>e$ must be satisfied for every $t$, where $e$ is some predefined safety distance. Geometrically, we can observe safety spheres or circles of radius $e/2$ with the moving objects at their centers (Figure~\ref{fig:safety_distance}(a)--(b)). The demand $\|x(t)-y(t)\|_2>e$ means that these circles/spheres must not touch or intersect at any moment. If an object moves in a straight line from its starting to its ending position, then these circles/spheres depict a capsule-like shape (Figure~\ref{fig:safety_distance}(c)). Optimizing the paths of such objects is easier if the set of such capsules that do not touch or intersect is larger. This means that the problem we study can also be represented as a type of $\mathcal{C}$-matching with capsules of radius $e/2$ as shapes, but with the difference that the vertices are not on the boundaries, as in \citet{Biniaz2018}, but inside the shapes, thus more realistically representing the non-conflicting demand that is modeled through safety distance, which is extensively used  in air-traffic management \citep{Pallottino2002, hwang2007, Bilimoria}, agent path planning \citep{Berg2008, ijcai2018p74, andreychuk2022}, robotics \citep{Owen2005, Berg2011, turpin2014, Adler2015}, UAVs \citep{IVIC2023, Huang2024, Moosavi2025}, etc. In \cite{Hassan2021} the number of conflicts is the complexity measure, because it gives insight into air traffic complexity as well as controller workload. \citet{Cafieri2013} and \citet{Hasic2025} state that a high number of conflicts
leads to high memory and computing-time demands. \citet{Walker2022} empirically show that the runtime of conflict-based search
strongly correlates with the number of conflicts. The number of conflicts can be a natural goal function \citep{Cafieri2017}, where high values can lead to weak solutions \citep{dias2024}. Some problems in air traffic management are difficult to solve if every aircraft is in conflict with every other \citep{durand2009}.

The paper is organized as follows. In Section 2, we introduce the problem and prove NP-completeness. In Section 3, we prove the W[1]-completeness of the parameterized version of the problem. In Section 4 we give approximability results. Section 5 is the conclusion.

	\section{Problem Formulation and NP-completeness}\label{sec:2}
A \textit{geometric graph} is a graph whose vertices are fixed points in $\mathbb{R}^d$ ($d\ge 2$), connected by straight-line segments. Unlike in abstract graphs, the positions of vertices are predefined. The Euclidean distance between segments $f$ and $g$ is defined as $\dist(f, g) = \min\limits_{x\in f,  y\in g} \|x-y\|_2$.
We assume that the clearance $e>0$ is a constant rational number, and the space dimension $d\ge 2$ is a constant integer, unless stated otherwise.

Now we introduce a problem we observe.

\probdef
{Clearance-Constrained Geometric Perfect Matching in a Graph in $\mathbb{R}^d$}
{CCGPM($G$, $d$)}
{Geometric graph $G=(V,E)$ in $\mathbb{R}^d$.}
{Is there a perfect matching $M\subseteq E$ such that $\dist(f,g)>e$ for every
	$f,g\in M$, $f\ne g$?}

In order to avoid repetitions of definitions for various versions of the previous problem, we introduce a more general notation. We write $\mathrm{CCG}T\mathrm{M}(\mathcal{X},d)$ for the clearance-constrained geometric
matching problem on graph class $\mathcal{X}$ in $\mathbb{R}^d$, where
$T\in\{\mathrm{P},\mathrm{S},k,\mathrm{M}\}$ specifies the target: a perfect matching, a
saturating matching (a matching that covers every vertex of the smaller part of the bipartition), a matching of size at least $k$, or one of maximum cardinality. The class $\mathcal{X}$ is one of $K_{n,n}$, $K_{m,n}$, $K_n$, Bip (bipartite graphs), or $G$ (arbitrary
geometric graphs). By varying $T$ or $\mathcal{X}$ we obtain specific problems. For example, \textsc{CCGPM($K_{n,n}$, 2)} is the problem of deciding if there is a perfect matching in $K_{n,n}$, where $K_{n,n}$ is complete bipartite geometric graph in a plane.

In order to prove that \textsc{CCGPM($K_{n,n}$, 2)}  is NP-hard, we will construct a reduction from \textsc{Planar 3Sat3}. 

\probdef
{Planar 3-Satisfiability with at Most Three Occurrences per Variable}
{Planar 3Sat3}
{A set of logical variables $U=\{x_1,\ldots,x_n\}$, and a collection of clauses $\mathcal{C}=\{c_1,\ldots,c_m\}$ over $U$.  Each clause is a logical disjunction of literals and  has at most three literals. Each variable appears in at most three clauses. The undirected graph $G=(V,E)$ is planar, where $V=U\cup \mathcal{C}$, $E=\{(x, c)\mid c\in \mathcal{C}, x\in c \text{ or } \neg{x}\in c\}$. }
{Are there values of $x_i\in\{0,1\}$ ($i=1,\ldots,n$) such that every clause $c_j$ ($j=1,\ldots,m$) is true?}

\citet{Cerioli2011} proved that \textsc{Planar 3Sat3} is NP-complete, using a reduction from the NP-hard problem \textsc{Planar 3Sat} \citep{Lichtenstein1982}.

By $x_i$ ($i=1,\ldots,n$) and $c_j$ ($j=1,\ldots,m$) we denote variables and clauses. Since it does not create confusion, we use the same labels for their corresponding gadgets.

\begin{figure}
	\centering
	\includegraphics{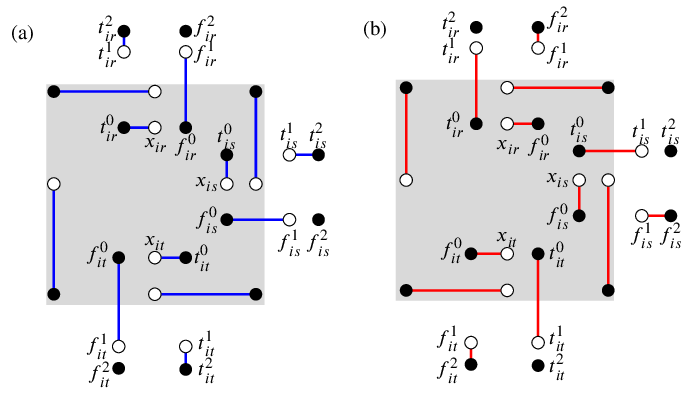}
	\caption{
	Variable gadget. Variable $x_i$ appears in clauses $c_t$, $c_r$, and $c_s$.
	\textbf{(a)} Gadget matching for $x_i=1$. 
	\textbf{(b)} Gadget matching for $x_i=0$. }
	\label{fig:variable_gadget_1}
\end{figure}

\begin{figure}
	\centering
		\includegraphics{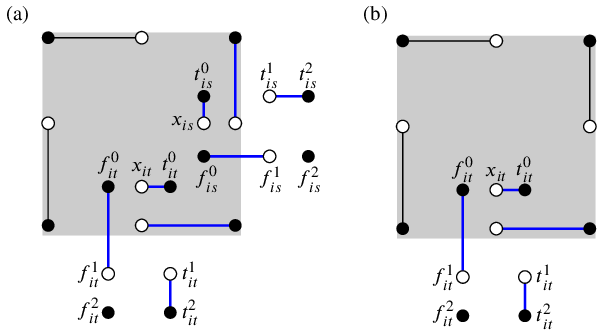}
	\caption{Gadget for variable $x_i$ that appears in fewer than three clauses.
		\textbf{(a)} A variable gadget if $x_i$ appears in exactly two clauses and $x_i=1$. 
		\textbf{(b)} A variable gadget if  $x_i$ appears in exactly one clause and $x_i=1$.}
	\label{fig:variable_gadget_2}
\end{figure}

We introduce three types of gadgets: variable, clause, and wire gadgets. By vertex coloring, we distinguish the two parts of the bipartition; black and white vertices represent the sets $A$ and $B$ of the bipartition of $K_{n,n}=(A\uplus B,E)$, respectively. 
Figure \ref{fig:variable_gadget_1} depicts a variable gadget assigned to a variable $x_i$, and clauses $c_r$, $c_t$, and $c_s$ contain $x_i$ or $\neg{x_i}$. For $x_i=1$ (Figure \ref{fig:variable_gadget_1}(a)) vertices $x_{ir}$, $x_{is}$, and $x_{it}$ are matched with $t_{ir}^0$, $t_{is}^0$, and $t_{it}^0$, respectively.
On the other hand,  for $x_i=0$ (Figure \ref{fig:variable_gadget_1}(b)), the same vertices are matched with $f_{ir}^0$, $f_{is}^0$, and $f_{it}^0$.
The situation where $x_i$ appears in exactly one or two clauses is depicted in Figure \ref{fig:variable_gadget_2}.

\begin{figure}
	\centering
		\includegraphics{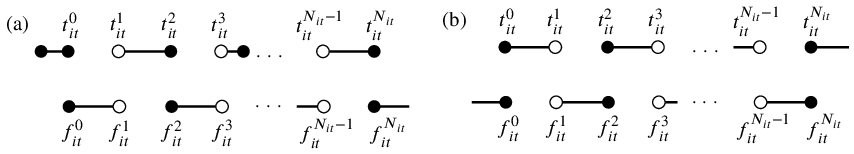}
	\caption{Wire gadget. 
		\textbf{(a)} Matching for the case when $x_i=1$. 
		\textbf{(b)} Matching for the case when $x_i=0$.}
	\label{fig:wire_gadget_1}
\end{figure}

If a variable $x_i$ appears in a clause $c_t$, then we connect the corresponding variable and clause gadgets by a wire gadget. The purpose of wire gadgets is to transfer information about variable truth values to clause gadgets. The wire gadget that connects $x_i$ to $c_t$  consists of two arrays of points: $t_{it}^l$ and $f_{it}^l$ ( $l=0,\ldots,N_{it}$) (Figure \ref{fig:wire_gadget_1}). If  $x_i=1$ (Figure \ref{fig:wire_gadget_1}(a)), then $x_{it}$ is matched with $t_{it}^0$, $t_{it}^j$ is  matched with $t_{it}^{j+1}$ ($j=1,3,\ldots,N_{it}-1$). Each vertex $f_{it}^{j}$ is matched with $f_{it}^{j+1}$ ($j=0,2,\ldots,N_{it}-2$), while $f_{it}^{N_{it}}$ is matched to a vertex in the clause gadget. If $x_i=0$, then a similar matching holds (Figure \ref{fig:wire_gadget_1}(b)), with the difference that $f_{it}^0$ is matched with $x_{it}$, and $t_{it}^{N_{it}}$ is matched to a vertex in the clause gadget.

\begin{figure}
	\centering
	\includegraphics{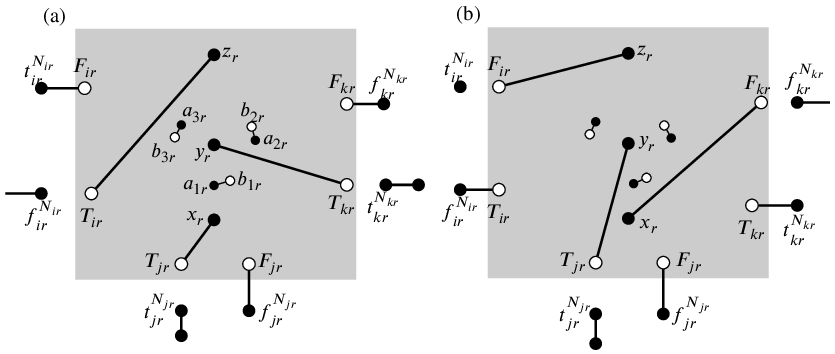}
	\caption{Gadget assigned to a clause $c_r = \neg{x_i} \lor x_j \lor x_k$. Since $x_i$ is negated, $F_{ir}$ and $T_{ir}$ have switched places.
			\textbf{(a)} Matching for $x_i=0$, $x_j=1$, $x_k=1$. 
			\textbf{(b)}  Matching for $x_i=1$, $x_j=1$, $x_k=0$. 
	}
	\label{fig:claus_gadget_1}
\end{figure}

Figure \ref{fig:claus_gadget_1} depicts a clause gadget assigned to $c_r=\neg{x_i} \lor x_j \lor x_k$.  The clause gadget consists of nine vertices: $T_{ir}$, $F_{ir}$, $T_{jr}$, $F_{jr}$, $T_{kr}$, $F_{kr}$, $x_r$, $y_r$, and $z_r$, and six additional ``small'' vertices: $a_{1r}$, $a_{2r}$, $a_{3r}$, $b_{1r}$, $b_{2r}$, and $b_{3r}$. We place the small vertices so that we isolate $y_r$ from $F_{ir}$, $F_{jr}$, and $F_{kr}$, i.e., each of the segments $F_{ir}y_r$, $F_{jr}y_r$, and $F_{kr}y_r$ intersects $a_{1r}b_{1r}$, $a_{2r}b_{2r}$, or $a_{3r}b_{3r}$. 
If $x_k=1$, then $T_{kr}$ is matched with  $x_r$, $y_r$, or $z_r$ (Figure \ref{fig:claus_gadget_1}(a)), while $F_{kr}$ is matched with $f_{kr}^{N_{kr}}$. 
For $x_k=0$, $F_{kr}$ is matched with $x_r$ or $z_r$ (Figure \ref{fig:claus_gadget_1}(b)), while $T_{kr}$ is matched with $t_{kr}^{N_{kr}}$.  
Since $x_i$ is negated in $c_r$, we switch the places of  $F_{ir}$ and $T_{ir}$. Hence, we have an opposite matching, i.e. for $x_i=0$ vertex $T_{ir}$ is matched with  $x_r$, $y_r$, or $z_r$, and  $F_{ir}$ is matched with $t_{ir}^{N_{ir}}$. 

\begin{figure}
	\centering
	\includegraphics{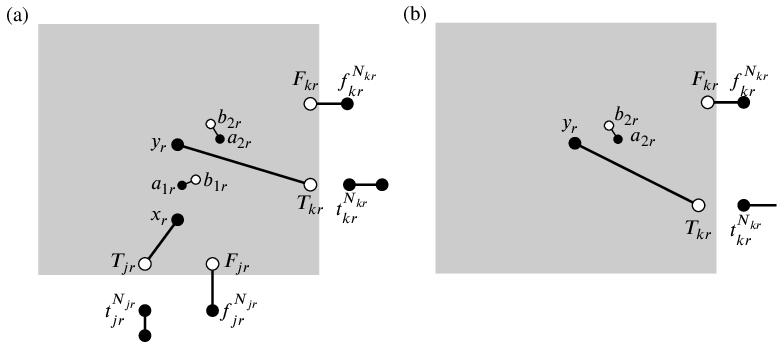}
	\caption{Clause gadget with fewer than three literals. 
		\textbf{(a)} The clause gadget assigned to $c_r=x_j\lor x_k$ with the matching corresponding to $x_j=x_k=1$. 
		\textbf{(b)} The clause gadget assigned to $c_r=x_k$ with the matching corresponding to $x_k=1$. 
	}
	\label{fig:clause_gadget_3b}
\end{figure}

Figure \ref{fig:clause_gadget_3b} depicts a clause gadget with one or two literals.

\begin{figure}
	\centering
	\includegraphics{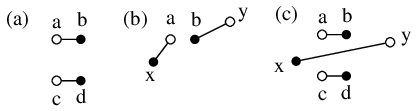}
	\caption{Forbidding pairs.  
		\textbf{(a)}  Pairs $\{a,b\}$ and $\{c,d\}$ are forbidding pairs. We have $\|a-b\|_2=\|c-d\|_2=\varepsilon \ll e$, and $\dist(ab, cd)\in (e, 2e)$.
		\textbf{(b)} If $a$ and $b$ are not matched to each other, but to some $x$ and $y$, then $\dist(ax, by)\le \varepsilon$, i.e., we have a conflict between segments $ax$ and $by$.
		\textbf{(c)} Segment $xy$ passes between $ab$ and $cd$. Since $\dist(ab, cd)<2e$, we have $\dist(ab,xy)<e$ or $\dist(cd, xy)<e$, i.e., we have a conflict between segments.  }
	\label{fig:forbidding_pairs_1}
\end{figure}

 How do we achieve the described matching inside gadgets, i.e., how do we prevent an unwanted matching? We will use \textit{forbidding pairs} (Figure \ref{fig:forbidding_pairs_1}). First, note that two segments, $f$ and $g$, are \emph{conflicting} if $\dist(f,g) \le e$. A forbidding pair is a pair of vertices, one black and one white, at a distance less than $e$. We can take any sufficiently small distance; let us take some $\varepsilon \ll e$. Neighboring forbidding pairs are at a distance from the interval $(e,2e)$ (Figure \ref{fig:forbidding_pairs_1}(a)). As a result, we have that in a nonconflicting perfect matching, vertices from the same forbidding pair must be matched to each other. Namely, let $\{a,b\}$ be a forbidding pair. If they are not matched to each other, then they are matched to other vertices (Figure \ref{fig:forbidding_pairs_1}(b)). Let $a$ be matched to $x$, and $b$ to $y$. From $\dist(a,b)=\varepsilon$, we obtain $\dist(ax, by) < e$. Hence, this matching is conflicting. Next, let $\{a,b\}$ and $\{c,d\}$ be neighboring forbidding pairs (Figure \ref{fig:forbidding_pairs_1}(c)). If, in a matching, there  is a segment $xy$ that passes between $ab$ and $cd$, since $\dist(ab, cd)<2e$, we obtain $\dist(ab,xy)<e$ or $\dist(cd, xy)<e$. Hence, such a matching is conflicting. 

\begin{figure}
	\centering
	\includegraphics{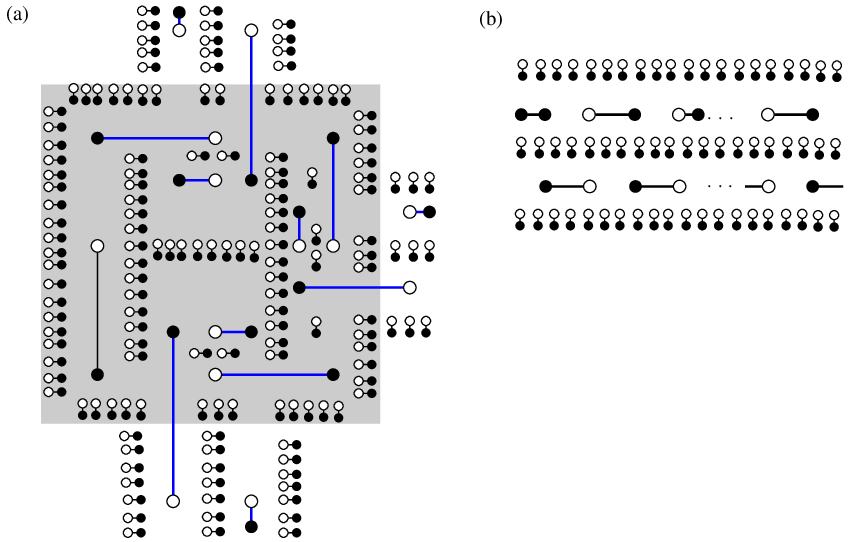}
	\caption{Variable gadget \textbf{(a)} and wire gadget \textbf{(b)} updated with forbidding pairs.}
	\label{fig:gadgets_with_walls}
\end{figure}

The fact that, in a non-conflicting perfect matching, vertices from the same forbidding pair must match between themselves, we will use to form a wall-like structure that will prevent other vertices from unwanted matching. Note that we have already used forbidding pairs in the construction of clause gadgets -- we denoted them by $a_{1r}$, $b_{1r}$, $a_{2r}$, $b_{2r}$, $a_{3r}$, $b_{3r}$. Updated variable and wire gadgets are given in Figure \ref{fig:gadgets_with_walls}. We build a wall-like structure around every gadget. In this way, we ensure that vertices from the gadgets are not matched to some faraway vertex. Inside a gadget, we put a forbidding pair between any two vertices that are not supposed to be matched -- no matter whether they are from the same or different vertex partitions. 

\begin{figure}
	\centering
	\includegraphics{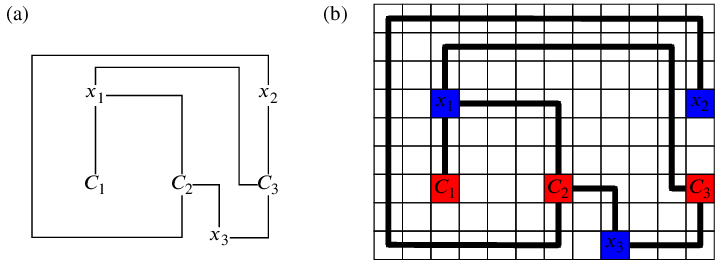}
	\caption{Planar graph assigned to $\Phi = (x_1) \land (\neg x_1 \lor x_2 \lor x_3)   \land (x_1 \lor x_2 \lor \neg x_3)$. 
		\textbf{(a)} Planar graph in orthogonal form.
		\textbf{(b)} Orthogonal grid embedding of the \textsc{Planar 3Sat3} instance $\Phi$. This discrete layout serves as the exact spatial blueprint for the placement and routing of all gadgets.	}
	\label{fig:3sat3}
\end{figure}

Since we reduce from \textsc{Planar 3Sat3}, we can construct gadgets so that wire gadgets do not intersect each other. Figure \ref{fig:3sat3}(a) depicts a planar graph assigned to a logical formula $\Phi = (x_1) \land (\neg x_1 \lor x_2 \lor x_3)   \land (x_1 \lor x_2 \lor \neg x_3)$, and Figure \ref{fig:3sat3}(b) gives a construction assigned to $\Phi$ that consists of variable, clause, and wire gadgets.

\begin{figure}
	\centering
	\includegraphics{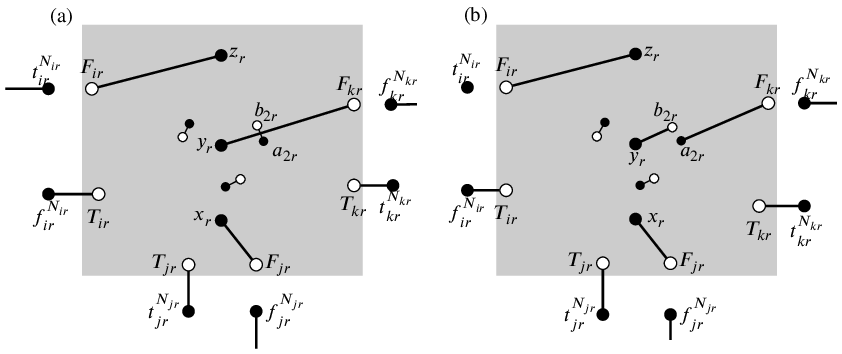}
	\caption{Every matching in a clause gadget with all literals false produces a conflict. 
		\textbf{(a)} A conflict between segments $F_{kr}y_r$ and $a_{2r}b_{2r}$. 
		\textbf{(b)} A conflict between segments $a_{2r}F_{kr}$ and $b_{2r}y_r$.  }
	\label{fig:clause_gadget_4}
\end{figure}

If all literals of a clause are false, then inside the  clause gadget we cannot form a matching without conflicts (Figure~\ref{fig:clause_gadget_4}). Because all literals are false, we match $F_{ir}$, $F_{jr}$, and $F_{kr}$ with $x_r$, $y_r$, and $z_r$.
Since $y_r$ is isolated from $F_{ir}$, $F_{jr}$, and $F_{kr}$ by the forbidding pairs, we cannot avoid a conflict.

The next theorem states one of the main results in this paper.

\begin{theorem}\label{th:NPC}
The following holds:
\begin{enumerate}
	\item[(a)] \textsc{CCGPM($K_{n,n}$, 2)} is NP-complete. %[(a)]
	\item[(b)] \textsc{CCGPM($K_{n,n}$, $d$)} is NP-complete for every fixed integer $d\ge 2$.
	\item[(c)] \textsc{CCGPM($K_{n,n}$, $d$)} is NP-complete also when $d$ is a part of the
	input. Moreover, parameterized by $d$, it is then para-NP-hard.
	\end{enumerate}
\end{theorem}
\begin{proof}
	
\textbf{(a)} Let $U=\{x_1,\ldots,x_n\}$ and a collection of clauses $\mathcal{C}=\{c_1,\ldots,c_m\}$ over $U$ be an instance of \textsc{Planar 3Sat3}, and $N=n+m$.

A connected planar graph of maximum degree at most four admits a planar orthogonal grid drawing computable in $O(N)$ time on an $N\times N$ grid \citep{biedl1998}.
	
 Every clause and variable gadget takes one block. Wire gadgets take a sequence of contiguous grid cells corresponding to their orthogonal routing paths. This enables us to strictly control the shape of the wire gadgets and the porting points of the variable and clause gadgets (Figure \ref{fig:3sat3}(b)).

Using variable, clause, and wire gadgets, we construct an instance $K_{n',n'} = (A\uplus B, E)$, $e>0$ of \textsc{CCGPM($K_{n,n}$, 2)} corresponding to the instance of  \textsc{Planar 3Sat3} as discussed earlier. By $A$ we denote the set of all black vertices, and by $B$ the set of all white vertices of the gadgets. 

The dimension of one block is $D\times D$, where $D>0$ is a sufficiently large constant that enables us to place one gadget  together with corresponding forbidding pairs so that there is no conflict for the matching described in the gadget construction. In this way, we obtain a grid of area $N^2D^2$. The smallest distance between two points is a constant $\varepsilon$. Hence, we can construct nonintersecting circles of radius $\varepsilon/2$ around every vertex. The number of vertices in the grid is at most $N^2D^2/((\varepsilon/2)^2\pi) = cN^2$, where $c>0$ is a constant. Hence our reduction is polynomial.

\medskip\noindent Assume there are values of $x_i^0\in\{0,1\}$ assigned to $x_i$ ($i=1,\ldots,n$) such that each $c_r$ ($r=1,\ldots,m$) is true. Let us prove that we can construct a conflict-free perfect matching in $K_{n',n'}$, denoted by $M$. In forbidding pairs $\{a,b\}$, we match every $a$ with its corresponding $b$.  

By $x_{i_r}$, we denote a variable that induces a true literal in $c_r$ for $x_{i_r}=x_{i_r}^0$. Let us observe the case when $\neg{x_{i_r}}\in c_r$ and $x_{i_r}^0=0$. Observe the part of $K_{n',n'}$ that corresponds to the gadget $x_{i_r}$ (Figure \ref{fig:variable_gadget_1}). In the matching $M$ we include the following segments: $x_{i_rr}f_{i_rr}^0$, $t_{i_rr}^0t_{i_rr}^1$. Following the matching on the wire gadget, as depicted in Figure \ref{fig:wire_gadget_1}, we obtain that $t_{i_rr}^{N_{i_rr}}$ is matched with a vertex from the clause gadget $c_r$. Since $\neg{x_{i_r}}\in c_r$, that vertex is $F_{i_rr}$ (Figure \ref{fig:claus_gadget_1}). Hence, $T_{i_rr}$ is matched to $x_r$, $y_r$, or $z_r$. No matter which of the remaining vertices inside $c_r$ we match, we can always find a matching without conflict.   
The case when $x_{i_r}\in c_r$ and $x_{i_r}^0=1$ is analyzed similarly. 

We repeat the previous argument for every $c_r$, and we obtain a perfect matching without conflicts.

\medskip\noindent Now we assume that there is a conflict-free perfect matching $M$ in $K_{n',n'}$, and prove there are values  $x_i^0\in\{0,1\}$ of  $x_i$ ($i=1,\ldots,n$) such that each $c_r$ ($r=1,\ldots,m$) is true. For every forbidding pair $\{a,b\}$ we have $ab\in M$, because otherwise we would obtain a conflict (Figure \ref{fig:forbidding_pairs_1}). Because of forbidding pairs, we have very limited options for possible matchings, and they are described in the  gadget construction phase. 

Let us observe the gadget $c_r$ (Figure \ref{fig:claus_gadget_1}), and assume that  $T_{ir}$, $T_{jr}$, $T_{kr}$ are matched outside $c_r$, i.e. matched with one of the vertices $t_{ir}^{N_{ir}}$, $f_{ir}^{N_{ir}}$, $t_{jr}^{N_{jr}}$, $f_{jr}^{N_{jr}}$, $t_{kr}^{N_{kr}}$, $f_{kr}^{N_{kr}}$. Then, $F_{ir}$, $F_{jr}$, $F_{kr}$ are matched with $x_r$, $y_r$, or $z_r$, not necessarily in this order. Since $y_r$ is blocked by $a_{lr}b_{lr}$ ($l=1,2,3$) from $F_{ir}$, $F_{jr}$, $F_{kr}$, we must obtain a conflict. Since we do not have a conflict, at least one of $T_{ir}$, $T_{jr}$, $T_{kr}$ must be matched with $x_r$, $y_r$, or $z_r$.

Let $c_r$ be a gadget, and let $x_{i_r}$ be a variable of $c_r$ such that $T_{i_rr}$ is matched to $x_r$, $y_r$, or  $z_r$. Depending on whether $x_{i_r}\in c_r$ or  $\neg{x_{i_r}}\in c_r$, we set $x_{i_r} = 1$, or $x_{i_r}=0$, respectively. Assume that we did this for  $x_{i_r}$ twice by observing $c_{r}$ and $c_{p}$. Let us prove that both times we assigned the same value to $x_{i_r}$. Assume the opposite: at $c_r$ we assigned 1, and at $c_p$ we assigned 0 to $x_{i_r}$. Then $x_{i_r}\in c_r$ and $\neg{x_{i_r}}\in c_p$. 
Since $T_{i_{r}r}$ and $T_{i_{r}p}$ are paired with the vertices from $c_{r}$ and $c_{p}$, we have that $F_{i_{r}r}$ and $F_{i_{r}p}$ are matched with $f_{i_rr}^{N_{i_rr}}$ and  $t_{i_rp}^{N_{i_rp}}$, respectively. From the matching rules for wire gadgets (Figure \ref{fig:wire_gadget_1}), we have $f_{i_rr}^0f_{i_rr}^1\in M$ and $t_{i_rp}^0t_{i_rp}^1\in M$.  Hence,  $x_{i_rr}t_{i_rr}^0\in M$ and $x_{i_rp}f_{i_rp}^0\in M$, but it is impossible to obtain such a matching inside the gadget $x_{i_r}$ without conflict, a contradiction. We conclude that for every clause $c_r$ we have  a variable in that clause to which we can assign a value so that $c_r=1$. In this process, we will not assign different values to the same variable. 

\medskip\noindent With this, we conclude the proof of NP-hardness.
The problem is obviously in NP. Hence, \textsc{CCGPM($K_{n,n}$, 2)} is NP-complete.

\medskip\noindent\textbf{(b)} \textsc{CCGPM($K_{n,n}$, 2)} is a special case of \textsc{CCGPM($K_{n,n}$, $d$)} when $K_{n,n}$ is contained in a plane inside $\mathbb{R}^d$. Hence, \textsc{CCGPM($K_{n,n}$, $d$)} is NP-hard for all $d\ge 2$. Since \textsc{CCGPM($K_{n,n}$, $d$)} being in NP is obvious, we obtain that \textsc{CCGPM($K_{n,n}$, $d$)} is NP-complete.

\medskip\noindent\textbf{(c)}  \textsc{CCGPM($K_{n,n}$, 2)} is a special case of \textsc{CCGPM($K_{n,n}$, $d$)} when $d=2$.  Hence, \textsc{CCGPM($K_{n,n}$, $d$)} is NP-hard if we treat $d$ as a part of the input. Membership in NP is obvious, hence, the problem is NP-complete.

Since the problem is NP-hard already for the fixed value $d=2$, it is para-NP-hard parameterized by $d$. \qed
\end{proof}

\begin{corollary}\label{cor:NPC-classes}
	The following holds:
	\begin{enumerate}
		\item[(a)] \textsc{CCGPM($G$, $d$)}, \textsc{CCGSM($K_{m,n}$, $d$)}, \textsc{CCGPM(Bip, $d$)}, \textsc{CCGPM($K_{n}$, $d$)}
		are NP-complete for  every fixed integer $d\ge 2$.
		\item[(b)]  These four problems are NP-complete also when $d$ is a part of the input. Moreover, parameterized by $d$, they are 
		para-NP-hard.
\end{enumerate}
\end{corollary}
\begin{proof}
	\textbf{(a)} \textsc{CCGPM($K_{n,n}$, 2)} is a special case of \textsc{CCGPM($G$, $d$)},
	\textsc{CCGPM(Bip, $d$)}, and \textsc{CCGSM($K_{m,n}$, $d$)} (the last one for $m=n$), so
	these are NP-hard by Theorem~\ref{th:NPC}. 
	
	The construction of Theorem~\ref{th:NPC} does not
	use bipartiteness, since the forcing relies entirely on forbidding pairs; hence, the same
	reduction proves NP-hardness of \textsc{CCGPM($K_{n}$, $d$)}. Membership in NP is obvious; hence, these problems are NP-complete.

	\medskip\noindent\textbf{(b)} Follows as in Theorem~\ref{th:NPC}(c).\qed
\end{proof}
	\section{W[1]-completeness}\label{sec:W1}

In this section we consider the
variants of the problems in which we ask for a matching of size at least $k$. In this way we introduce problems parameterized by $k$, and prove that
they are W[1]-complete; the same reduction gives NP-completeness as a byproduct.

We say that $I\subseteq V$ is an \emph{independent set} if no two vertices from $I$ are adjacent. 
We will obtain the main result of this section by using  a reduction from the following problem.

\probdef{$k$-Independent Set in Unit Disk Graph}
{$k$IS-UDG}
{A set of points in the plane $V=\{v_1, v_2, \ldots, v_n\}$, and an integer $k>0$. Let $\dist$ be the Euclidean distance in the plane, and $G=(V,E)$ be a graph such that $\{v_i, v_j\}\in E$ if $\dist(v_i,v_j)\le 1$ and $v_i\ne v_j$.}
{Is there an independent set $I\subseteq V$ such that $|I|\ge k$?}

Note that in \textsc{CCG$k$M} we ask whether there is a matching of size at least $k$.

\begin{theorem}\label{th:W1-hard}
	The following holds:
	\begin{itemize}
		\item[(a)] \textsc{CCG$k$M($K_{n,n}$, 2)} and \textsc{CCG$k$M($K_{n}$, 2)} are W[1]-hard parameterized by $k$, and NP-complete.
		\item[(b)] For any constant integer $d\ge 2$, \textsc{CCG$k$M($G$, $d$)} is W[1]-complete parameterized by $k$, and NP-complete.
		\item[(c)] \textsc{CCG$k$M($K_{n,n}$, 2)} and \textsc{CCG$k$M($K_{n}$, 2)} are W[1]-complete parameterized by $k$.
	\end{itemize}
\end{theorem}
\begin{proof}
	\textbf{(\textit{a})} We will construct a  reduction from \textsc{$k$-Independent Set in Unit Disk Graph}. Let $(V,k')$ with $V=\{v_1,\ldots,v_n\}$ be an instance of \textsc{$k$-Independent Set in Unit Disk Graph}, and let $G=(V,E)$ be the corresponding unit disk graph.
	
	\medskip\noindent Let $D_{min}=\min \{\|v_i-v_j\|_2 \mid v_i,v_j\in V\text{ and } \|v_i-v_j\|_2>1\}$. Then $D_{min}>1$. Next, let $\overline{D}$ be a rational constant with $1<\overline{D}\le D_{min}$. We can take $\overline{D}=\frac{2D_{min}^2}{D_{min}^2+1}$, if $D_{min}$ is defined.

	If $D_{min}$ is undefined, i.e. all pairwise distances in $V$ are at most 1, we set $\overline{D}:=2$. Next, let $\delta$ be a rational constant such that	$0<\delta<\frac{e(\overline{D}-1)}{2(\overline{D}+1)}$, and let $C:=e-2\delta$. The constants $\overline{D}$, $\delta$, and $C$ can be obtained in $n^{O(1)}$ steps. Since $\overline{D}-1<\overline{D}+1$, we have $0<\delta<e/2$, and hence $0<C<e$. Note that:
	\begin{align}
		C+\delta &= e-\delta < e, \label{eq:adjclose}\\
		C\overline{D}-2\delta &= e\overline{D}-2\delta(\overline{D}+1) > e\overline{D}-e(\overline{D}-1) = e. \label{eq:indfar}
	\end{align}
	
	\medskip\noindent Let $A=\{C\cdot v_i\mid v_i\in V \}$, $B=\{C\cdot v_i+(\delta,0)\mid v_i\in V\}$, and $k=k'$. We can choose $\delta$ so that the $2n$ points of $A\cup B$ are pairwise distinct. Namely, from $C\cdot v_i = C\cdot v_j+(\delta,0)$ we obtain $v_i-v_j=\left(\frac{\delta}{e-2\delta},0\right)$; the map $\delta\mapsto\frac{\delta}{e-2\delta}$ is injective on $(0,e/2)$, and there are at most $n(n-1)$ difference vectors $v_i-v_j$, so at most $n(n-1)$ values of $\delta$ are excluded. Consequently, every point of $A\cup B$ has a unique representation $C\cdot v+t\cdot(\delta,0)$ with $v\in V$ and $t\in\{0,1\}$; we call $v$ the \emph{origin} of that point.
	
	We consider both graphs $K_{n,n}$ and $K_{2n}$ on the vertex set $A\cup B$. For the first problem, the reduction outputs the complete bipartite geometric graph $K_{n,n}=(A\uplus B, E')$ together with $k$. For the second problem, it outputs the complete geometric graph on the $2n$ points of $A\cup B$, denoted by $K_{2n}=(A\cup B, E'')$, together with $k$. The reductions run in $n^{O(1)}$ steps. The relation between the parameters is $k=k'$. Hence, these are parameterized reductions. Since $E'\subseteq E''$, every non-conflicting matching in $K_{n,n}$ is also a non-conflicting matching in $K_{2n}$. Hence it suffices to prove the following two claims:
	(\textit{i}) if $G$ has an independent set of size at least $k'$, then $K_{n,n}$ has a non-conflicting matching of size at least $k$;
	(\textit{ii}) if $K_{2n}$ has a non-conflicting matching of size at least $k$, then $G$ has an independent set of size at least $k'$.

	\medskip\noindent\emph{Proof of (\textit{i}).} Assume there is an independent set $I\subseteq V$ such that $|I|\ge k'$, and let $I=\{p_1,p_2,\ldots,p_t\}$, $t\ge k'$. Take $h_i=\{C\cdot p_i,\, C\cdot p_i+(\delta,0)\} \in E'$ ($i=1,\ldots,t$). Since $h_i$ ($i=1,\ldots,t$) are vertex-disjoint, we have that $M=\{h_1,h_2,\ldots,h_t\}$ is a matching in $K_{n,n}$. Let $i\ne j$, and let $x\in h_i$ and $y\in h_j$ be such that $\dist(h_i,h_j)=\|x-y\|_2$. Note that $\|C p_i-x\|_2\le \delta$ and $\|C p_j-y\|_2\le \delta$, because the segments $h_i$ and $h_j$ have length $\delta$. Since $I$ is an independent set, we have $\|p_i-p_j\|_2>1$, and hence $\|p_i-p_j\|_2\ge D_{min}\ge \overline{D}$ (in particular, $D_{min}$ is defined). From the triangle inequality, we have:
	\begin{equation*}
	\|Cp_i-Cp_j\|_2 \le \|Cp_i-x\|_2 + \|x-y\|_2 + \|y-Cp_j\|_2\le \delta +\|x-y\|_2 + \delta.
	\end{equation*}
	
	Therefore
	\begin{equation*}
		\dist(h_i,h_j) = \|x-y\|_2 \ge \|C p_i - C p_j\|_2 - 2\delta = C\|p_i-p_j\|_2-2\delta \ge C\overline{D}-2\delta > e
	\end{equation*}
	by \eqref{eq:indfar}. Hence $M$ is a non-conflicting matching in $K_{n,n}$ of size $t\ge k'=k$.
	
	\medskip\noindent\emph{Proof of (\textit{ii}).} Assume $K_{2n}$ has a non-conflicting matching of size at least $k$, and let $f_1,f_2,\ldots,f_k$ be $k$ distinct edges of such a matching. For each $i$ choose an arbitrary endpoint $q_i$ of $f_i$, and let $v'_i\in V$ be its origin, i.e. $q_i=C\cdot v'_i+t_i\cdot(\delta,0)$ with $t_i\in\{0,1\}$. Let $i\ne j$. Since $q_i$ and $q_j$ are points of the segments $f_i$ and $f_j$, respectively, and since $|t_i-t_j|\le 1$, we obtain
	\begin{equation*}
		e < \dist(f_i,f_j) \le \|q_i-q_j\|_2 = \|C(v'_i-v'_j)+(t_i-t_j)(\delta,0)\|_2 \le C\|v'_i-v'_j\|_2+\delta.
	\end{equation*}
	If $v'_i=v'_j$, this yields $e<\delta$, contradicting $\delta<e/2$. If $\|v'_i-v'_j\|_2\le 1$, this yields $e<C+\delta$, contradicting \eqref{eq:adjclose}. Hence, the vertices $v'_1,v'_2,\ldots,v'_k$ are pairwise distinct and pairwise at distance greater than 1, i.e. pairwise non-adjacent in $G$. Therefore $\{v'_1,v'_2,\ldots,v'_k\}$ is an independent set in $G$ of size $k=k'$.

	\medskip\noindent Since \textsc{$k$-Independent Set in Unit Disk Graph} is W[1]-complete \citep{Marx2005}, both problems are W[1]-hard parameterized by $k$. 
	
	The previous reduction is polynomial in $n$, and \textsc{$k$-Independent Set in Unit Disk Graph} is NP-hard \citep{clark1990}. Hence, both problems are NP-hard. Obviously, they are in NP, and hence NP-complete.

	%%(b)%%
	\medskip\noindent\textbf{(\textit{b})} Let us first prove that \textsc{CCG$k$M($G$, $d$)} parameterized by $k$ is W[1]-hard. CCG$k$M($K_{n,n}$, $2$) is a special case of CCG$k$M($G$, $d$)  when $G=K_{n,n}$,  and $K_{n,n}$ is contained in the plane inside $\mathbb{R}^d$. From this and (\textit{a}) we obtain that CCG$k$M($G$, $d$)  is W[1]-hard. 
	
	\medskip\noindent Now we give a parameterized reduction from \textsc{CCG$k$M($G$, $d$)} to the \textsc{$k$-Independent Set} problem on general graphs, which is a W[1]-complete problem \citep{downey1995}.
	
	Let $G=(V,E)$ be an instance of \textsc{CCG$k$M($G$, $d$)}. We construct a conflict graph $H=(V_H,E_H)$ such that $V_H=E$, and $E_H=\{\{f,g\}\mid f,g\in V_H, f\ne g, \dist(f,g)\le e\}$. Note that $|V_H|=|E|\le \binom{|V|}{2}$. 
	
	A subset of $k$ vertices of $H$ is an independent set if and only if the corresponding $k$ edges of $G$ have pairwise Euclidean distance greater than $e$. Note that edges with pairwise distance greater than $e$ form a matching.
	
	Constructing the vertices of $H$ takes $O(|E|)$ time. The squared distance between two segments with rational endpoints is a rational number computable in polynomial time, so each comparison $\dist(f,g)\le e$ can be carried out exactly, and forming $E_H$ takes $O(|E|^2)$ such comparisons. Thus, the conflict graph $H$ can be constructed in polynomial time. Because this reduction maps instances of our problem to instances of \textsc{$k$-Independent Set} while keeping the parameter $k$ exactly the same, it is a valid parameterized reduction. Since \textsc{$k$-Independent Set} is in W[1], CCG$k$M($G$, $d$) is in W[1] as well, hence W[1]-complete.
	
	\medskip\noindent Again, CCG$k$M($K_{n,n}$, $2$) is a special case of CCG$k$M($G$, $d$). Since CCG$k$M($K_{n,n}$, $2$) is NP-hard, CCG$k$M($G$, $d$) is NP-hard too. Membership in NP is straightforward. Hence, CCG$k$M($G$, $d$) is NP-complete.
	
	%%(c)%%
	\medskip\noindent\textbf{(\textit{c})}
		W[1]-hardness is given by (\textit{a}). Membership in W[1] follows from (\textit{b}), because complete and complete bipartite balanced geometric graphs are special cases of more general geometric graphs in $\mathbb{R}^d$, $d\ge 2$. Therefore, \textsc{CCG$k$M($K_{n,n}$, 2)} and \textsc{CCG$k$M($K_{n}$, 2)} are W[1]-complete parameterized by $k$.\qed
\end{proof}

\begin{corollary}\label{cor:Ps-complete}
	Let $d\ge 2$ be a constant integer. Then  CCG$k$M($K_{m,n}$, $d$), CCG$k$M($K_{n,n}$, $d$), CCG$k$M(Bip, $d$), and CCG$k$M($K_{n}$, $d$) are  W[1]-complete parameterized by $k$ and NP-complete.
\end{corollary}

\begin{proof}
	CCG$k$M($K_{n,n}$, 2) is a special case of CCG$k$M($K_{m,n}$, $d$) obtained for $m=n$, and $K_{n,n}$ is inside a plane contained in  $\mathbb{R}^d$. In a similar manner, it is a special case of CCG$k$M($K_{n,n}$, $d$) and CCG$k$M(Bip, $d$). Also, CCG$k$M($K_n$, 2) is a special case of CCG$k$M($K_n$, $d$). Hence, by Theorem \ref{th:W1-hard}, all four problems are W[1]-hard parameterized by $k$ and NP-hard.
	
	Since 
	CCG$k$M($K_{m,n}$, $d$), 
	CCG$k$M($K_{n,n}$, $d$), 
	CCG$k$M(Bip, $d$), and
	CCG$k$M($K_{n}$, $d$)  
	are special cases of CCG$k$M($G$, $d$), from Theorem \ref{th:W1-hard}(\textit{b}) they are also in W[1], hence W[1]-complete.  Membership in NP is obvious. Hence, the four problems are NP-complete.\qed
\end{proof}

The following we state as obvious. 

\begin{corollary}\label{cor:Ps-complete_2}
	Corollary~\ref{cor:Ps-complete} also holds if $d\ge 2$ is not a fixed integer, but part of the input. 
\end{corollary}

	\section{Approximability}\label{sec:approx}

The main results in this section concern the optimization versions of the problem in which we are asking for a maximum clearance-constrained matching. By $\mathrm{OPT}$, we denote the maximum cardinality of a clearance-constrained matching of the given instance.

There exists a quasi-polynomial-time approximation scheme (QPTAS) for  CCGMM($G$, 2). In order to prove this, we will construct convex polygons that contain our capsules (Figure~\ref{fig:safety_distance}(\textit{c})), and then   we will use the result from \citet{adamaszekharpeledwiese2019}.  We need the following lemmas. 

\begin{lemma}\label{lemma:line}
	Let $f$ and $g$ be segments in the plane such that $\dist(f,g)>e$. Then, there is a line $l$ that separates these segments and such that $\dist(f,l)>e/2$ and $\dist(g,l)>e/2$.  
\end{lemma} 
\begin{proof}
	Let  $x'\in f$ and $y'\in g$ be such that $\|x'-y'\|_2 = \dist(f,g) =: D > e$, and $l$ be the perpendicular bisector of the segment $x'y'$.
	
	Let $y\in g$ be an arbitrary point. We will prove that $\dist(y,l)\ge \dist(y',l)=D/2$. Assume the opposite: $\dist(y,l)<D/2$ (Figure~\ref{fig:separation}(a)). Then there is a point $y''$ on the segment $yy'$ such that $\angle x'y''y'>90^\circ$; hence, $\|x'-y''\|_2<\|x'-y'\|_2$, which is a contradiction.
	
	We conclude that $g$ is parallel to $l$, or $y'$ is the endpoint of $g$ closest to $l$ (Figure~\ref{fig:separation}(b),(c)). Hence, $\dist(g,l)=D/2>e/2$.  Analogously, $\dist(f,l)=D/2>e/2$. Since $l$ separates $x'$ and $y'$, and $\dist(f,l)>0$ and $\dist(g,l)>0$, it also separates $f$ and $g$.\qed
	
\begin{figure}
	\centering
	\includegraphics{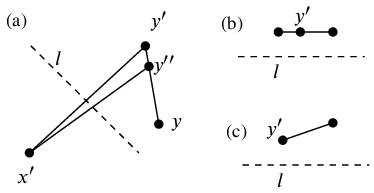}
	\caption{Separating line $l$ (dashed) in the proof of Lemma~\ref{lemma:line}.
		\textbf{(a)} If $\dist(y,l)<\dist(y',l)$, then some point $y''$ of the segment $yy'$ is closer to $x'$ than $y'$.
		\textbf{(b)} Segment $g$ is parallel to $l$.
		\textbf{(c)} Point $y'$ is the endpoint of $g$ closest to $l$.			
	}
	\label{fig:separation}
\end{figure}		
\end{proof}

For a segment $f$ in $\mathbb{R}^d$ and a real $r>0$, let $K_r(f)=\{x\in\mathbb{R}^d \mid \dist(x,f)\le r\}$ denote the \emph{capsule} of radius $r$ around $f$. Figure~\ref{fig:safety_distance}(c) depicts a capsule in the plane ($d=2$, $r=e/2$). By $\operatorname{int}(X)$, we denote the interior of the set $X$. 

\begin{lemma}\label{lem:polygon}
Let $G=(V,E)$ be a geometric graph in the plane, and let $e>0$ be a rational constant. For every $f\in E$, we can find, in polynomial time, a convex polygon $P_f$ with $O(|E|)$ vertices such that: 
\begin{enumerate}
	\item $\operatorname{int}(P_f)$ contains $K_{e/2}(f)$;
	\item $\dist(f,g)>e$ if and only if  $\operatorname{int}(P_f)$ and $\operatorname{int}(P_g)$ are disjoint.
\end{enumerate}
\end{lemma}
\begin{proof}
Let $E_{>e}(f) = \{g \in E\mid \dist(g,f)>e \}$. For every $f\in E$ and $g\in E_{>e}(f)$, by $l_{fg}$ we denote the line that separates $f$ and $g$ as described in Lemma \ref{lemma:line}. Note that $l_{fg} = l_{gf}$. Next, by $\pi_{fg}^f$ and $\pi_{fg}^g$ we denote the half-planes obtained from $l_{fg}$ that contain $f$ and $g$, respectively. Also note that $\pi_{fg}^f=\pi_{gf}^f$, and $\pi_{fg}^g=\pi_{gf}^g$. 

Let $P'_f=\bigcap_{g\in E_{>e}(f)}\pi_{fg}^f$. Since all $\pi_{fg}^f$ are convex sets that contain $f$, $P'_f$ is also a convex set that contains $f$.  From $\dist(f,l_{fg})>e/2$ (Lemma~\ref{lemma:line}), we obtain that $\pi_{fg}^f$ contains the capsule $K_{e/2}(f)$ in its interior. Hence,  $P'_f$ also contains  $K_{e/2}(f)$ in its interior.

If $P'_f$ is a convex polygon, then we take $P_f=P'_f$.

If $P'_f$ is not a convex polygon, let $R_f$ be a rectangle that contains $K_{e/2}(f)$ in its interior. Now take $P_f=P'_f\cap R_f$.

In both cases, $P_f$ is an intersection of at most $|E|+3$ half-planes, hence it has $O(|E|)$ vertices and is computable in polynomial time.

 \medskip\noindent If $\dist(f,g)>e$, for some $f,g\in E$, then the interiors of $\pi_{fg}^f$ and $\pi_{fg}^g$ are disjoint. Since $P_f\subset \pi_{fg}^f$ and $P_g\subset \pi_{fg}^g$, we obtain that the interiors of $P_f$ and $P_g$ are also disjoint. 
 
 \medskip\noindent Now we assume that the interiors of $P_f$ and $P_g$ are disjoint. Let us prove that $\dist(f,g)>e$. Assume the opposite, $\dist(f,g)\le e$. Then, $K_{e/2}(f)$ and $K_{e/2}(g)$ intersect or touch each other. Since $K_{e/2}(f)\subset \operatorname{int}(P_f)$ and $K_{e/2}(g)\subset \operatorname{int}(P_g)$, then $\operatorname{int}(P_f)$ and $\operatorname{int}(P_g)$ intersect, which is a contradiction. \qed
\end{proof}

\begin{theorem}\label{th:qptas}
 CCGMM($G$, 2)  admits a quasi-polynomial-time approximation scheme (QPTAS): for every fixed $\varepsilon>0$ one can compute in time $2^{\operatorname{poly}(\log |E|,\,1/\varepsilon)}\cdot |E|^{O(1)}$ a conflict-free matching of size at least $(1-\varepsilon)\cdot\mathrm{OPT}$, and it is NP-hard. 
\end{theorem}
\begin{proof}
	 Let $f,g\in E$ and $f\ne g$. Then $\operatorname{int}(P_f)\cap \operatorname{int}(P_g)=\emptyset$  $\iff$ $\dist(f,g)>e$ (Lemma~\ref{lem:polygon}). Note that any set $M\subseteq E$ with pairwise $\dist(f,g)>e$ is also a matching. Hence, a set
	$M\subseteq E$ is a conflict-free matching if and only if $\{P_f\mid f\in M\}$ is an
	independent set of the polygon family $\mathcal{P}=\{P_f\mid f\in E\}$. Therefore, $\mathrm{OPT}$ equals the maximum size of an independent
	set of $\mathcal{P}$.
	
	Each $P_f$ is a convex polygon, hence a simple polygon, so $\mathcal{P}$ is a valid instance of
	the maximum independent set of polygons problem. By Theorem~2.4 of
	\citet{adamaszekharpeledwiese2019}, for every fixed $\varepsilon>0$ one can compute in time
	$2^{\operatorname{poly}(\log m,\,1/\varepsilon)}\cdot n\log n$ an independent set of $\mathcal{P}$
	of size at least $(1-\varepsilon)$ times the maximum, where $m=|\mathcal{P}|=|E|$ and $n$ is the
	total number of polygon vertices. From the proof of Lemma~\ref{lem:polygon}, $n=O(|E|^2)$, so the running time
	is $2^{\operatorname{poly}(\log |E|,\,1/\varepsilon)}\cdot |E|^{O(1)}$. Returning the edges
	corresponding to the computed independent set yields a conflict-free matching of size at least
	$(1-\varepsilon)\,\mathrm{OPT}$. Here we take that the weight, mentioned in Theorem~2.4 \citep{adamaszekharpeledwiese2019}, of every polygon is equal to 1.
	
\medskip\noindent NP-hardness follows from Theorem~\ref{th:W1-hard}(\textit{b}), since CCG$k$M($G$, 2) is the decision version of CCGMM($G$, 2).\qed
\end{proof}

\begin{corollary}\label{cor:not-apx}
	Unless $\mathrm{NP}\subseteq\mathrm{DTIME}\!\left(2^{\operatorname{polylog}(n)}\right)$, \textsc{CCGMM($G$, 2)} is not APX-hard.
\end{corollary}
\begin{proof}
	It is a well-known fact that, unless $\mathrm{NP}\subseteq\mathrm{DTIME}\!\left(2^{\operatorname{polylog}(n)}\right)$, a problem that admits a QPTAS is not APX-hard. \qed
\end{proof}

We isolate a natural special case in which a PTAS does exist. It suggests that the obstruction to a PTAS is the presence of edges that are long relative to the clearance $e$: the capsules of such edges are long and thin, whereas short edges give fat capsules. We assume that $d\ge 2$ is a constant integer, and $c>1$ is a rational constant.

\optprobdef
{Short-Edge Clearance-Constrained Geometric Maximum Matching in a Graph in $\mathbb{R}^d$}
{SECCGMM($G$, $d$)}
{Geometric graph $G=(V,E)$ in $\mathbb{R}^d$ such that $\|f\|_2\le c\cdot e$ for every $f\in E$.}
{Find a maximum matching $M\subseteq E$ such that $\dist(f,g)>e$ for every $f,g\in M$ and $f\ne g$.}

We will also observe a parameterized version.

\probdef
{Short-Edge Clearance-Constrained Geometric $k$-Matching in a Graph in $\mathbb{R}^d$}
{SECCG$k$M($G$, $d$)}
{Geometric graph $G=(V,E)$ in $\mathbb{R}^d$ such that $\|f\|_2\le c\cdot e$ for every $f\in E$, and an integer $k>0$.}
{Is there a matching $M\subseteq E$ such that $|M|\ge k$, and  $\dist(f,g)>e$ for every $f,g\in M$ and $f\ne g$?}

\begin{theorem}\label{cl:capsules-ptas}
SECCGMM($G$, $d$) admits a polynomial-time approximation scheme (PTAS):
for every fixed $\varepsilon>0$, a non-conflicting matching of size at least
$(1-\varepsilon)\,\mathrm{OPT}$ can be computed in time
$|E|^{O(1/\varepsilon^{2d-2})}$, and it is NP-hard. SECCG$k$M($G$, $d$) is  W[1]-complete when parameterized by $k$, and it is NP-complete.
\end{theorem}
\begin{proof}
	Let us prove that SECCGMM($G$, $d$) admits a PTAS. We do this by proving that  the problem is equivalent to the maximum independent set problem on the family of
	capsules $\mathcal{K}=\{K_{e/2}(f)\mid f\in E\}$, and that the latter admits a PTAS.
	
	Two edges $f,g\in E$ satisfy
	$\dist(f,g)>e$ if and only if the closed capsules $K_{e/2}(f)$ and $K_{e/2}(g)$
	are disjoint. Moreover, any set of edges that is pairwise at distance greater
	than $e$ is automatically a matching. Hence, non-conflicting matchings of $G$ are exactly the
	independent sets of the intersection graph of $\mathcal{K}$, and the two
	optimization problems coincide.
	
	We verify the sufficient conditions of \citet[Section~4]{erlebach2005} for the
	existence of a PTAS for maximum independent set in the intersection graph of a
	family of objects in $\mathbb{R}^d$.
	
	\emph{Parameter $d$ is a constant (condition (i)).}  
	
	\emph{An enclosing ball is computable (condition (ii)).} For $f\in E$, let
	$m_f$ be the midpoint of $f$. The
	capsule $K_{e/2}(f)$ is contained in the ball $B_f$ of radius
	$R_f=(\|f\|_2+e)/2\le(c+1)e/2$ centered at $m_f$, and $B_f$ is computable in
	constant time. We assign $f$ to the level determined by the diameter of $B_f$,
	as in \citet{erlebach2005}.
	
		\emph{Bounded local packing (condition (iii)).} Each capsule $K_{e/2}(f)$
	contains the ball of radius $e/2$ centered at $m_f$. Let $Q$ be an axis-aligned
	cube of side $L=\kappa/(\kappa+1)^j$, and let $\mathcal{F}\subseteq\mathcal{K}$ be a subfamily of
	pairwise disjoint capsules, each of enclosing radius $R_f\le(c+1)e/2$, every
	member of which intersects $Q$. If $K_{e/2}(f)$ meets $Q$ then its center
	$m_f$ lies within distance $R_f\le(c+1)e/2$ of $Q$, so the inner ball of
	radius $e/2$ about $m_f$ is contained in the enlarged cube $Q^{+}$ of side
	$L+(c+2)e$. As the capsules in $\mathcal{F}$ are pairwise disjoint, so are
	these inner balls, and a volume comparison gives
	\[
	|\mathcal{F}|\cdot \omega_d\left(\tfrac{e}{2}\right)^{d}
	\ \le\ \bigl(L+(c+2)e\bigr)^{d},
	\]
	where $\omega_d$ is the volume of the unit ball in $\mathbb{R}^d$. In the
	subdivision of \citet{erlebach2005}, the relevant cubes at the level of an
	object satisfy $L\le \kappa$, so
	\[
	|\mathcal{F}|\ \le\ \frac{\bigl(L+(c+2)e\bigr)^{d}}{\omega_d\,(e/2)^{d}}
	\]
	is a constant independent of $|E|$ and of the position of $Q$. The same bound
	applies to the disjoint capsules meeting the boundary of a hyperrectangle of
	comparable side. Thus condition (iii) holds.

	\emph{Intersection tests are computable in polynomial time (condition (iv)).} Whether two
	capsules intersect is decided by comparing $\dist(f,g)$ with $e$, and whether a
	capsule meets an axis-aligned cube is decided by comparing the distance from
	the segment $f$ to the cube with $e/2$; both are computable in constant time.

	Hence, the conditions (i)--(iv) of \citet[Section~4]{erlebach2005} are satisfied. We conclude that the
	maximum independent set on $\mathcal{K}$ admits a PTAS with a running time $|E|^{O(1/\varepsilon^{2d-2})}$. From $\mathcal{K}$ we obtain a non-conflicting	matching of size at least $(1-\varepsilon)\,\mathrm{OPT}$.

	\medskip\noindent To prove NP-hardness of SECCG$k$M($G$, $2$), and W[1]-hardness when parameterized by $k$, we will reuse the reduction of Theorem \ref{th:W1-hard} from \textsc{$k$-Independent Set in Unit Disk Graph} to $K_{2n}$. 
	Let $G_{\le}$ be the subgraph of $K_{2n}$ consisting of all edges of length at most $c\cdot e$, and let the reduction output $(G_{\le},k)$ instead of $(K_{2n},k)$. By additionally requiring $\delta\le c\cdot e$, we obtain the edges $h_i=\{C\cdot p_i,\,C\cdot p_i+(\delta,0)\}$ of length $\delta\le c\cdot e$. 
	Hence, $h_i\in G_{\le}$, and by using the same argument as in the proof of Theorem \ref{th:W1-hard} we obtain that claim (\textit{i}) is unaffected, i.e., if $G$ has an independent set of size at least $k'$, then $G_{\le}$ has a non-conflicting matching of size at least $k$. 
	Claim (\textit{ii}) is proved for an arbitrary non-conflicting matching of $K_{2n}$, and every non-conflicting matching of the subgraph $G_{\le}$ is one of $K_{2n}$; hence claim (\textit{ii}) is also unaffected. The reduction is still computable in $n^{O(1)}$ steps and leaves the parameter unchanged, so SECCG$k$M($G$, $2$) is NP-hard and W[1]-hard parameterized by $k$. 
	
	Since SECCG$k$M($G$, $2$) is NP-hard, NP-hardness of SECCGMM($G$, $2$) follows trivially. 
	
	SECCGMM($G$, $2$) is a special case of SECCGMM($G$, $d$). Hence, SECCGMM($G$, $d$) is NP-hard. 
	Similarly, SECCG$k$M($G$, $2$) is a special case of SECCG$k$M($G$, $d$), which leads to that SECCG$k$M($G$, $d$) is NP-complete and W[1]-hard. 
	
	The membership in NP and in W[1] follows from Theorem~\ref{th:W1-hard}(\textit{b}), since SECCG$k$M($G$, $d$) is a special case of CCG$k$M($G$, $d$). Finally,  SECCG$k$M($G$, $d$) is W[1]-complete.\qed
\end{proof}

\begin{corollary}\label{cor:qptas-P}
	CCGMM($K_{m,n}$, 2), 
	CCGMM($K_{n,n}$, 2),
	CCGMM(Bip, 2), and
	CCGMM($K_{n}$, 2)   
	admit a QPTAS: for every fixed $\varepsilon>0$ one can compute in time $2^{\operatorname{poly}(\log|E|,\,1/\varepsilon)}\cdot|E|^{O(1)}$ a non-conflicting matching of size at least $(1-\varepsilon)\cdot\mathrm{OPT}$. Moreover, unless $\mathrm{NP}\subseteq\mathrm{DTIME}\!\left(2^{\operatorname{polylog}(n)}\right)$, none of these is APX-hard.
\end{corollary}
\begin{proof}
	CCGMM($K_{m,n}$, 2), 
	CCGMM($K_{n,n}$, 2),
	CCGMM(Bip, 2), and
	CCGMM($K_{n}$, 2)   
	are special cases of CCGMM($G$, 2), and Theorem \ref{th:qptas} applies. The absence of APX-hardness follows by the argument of Corollary \ref{cor:not-apx}.\qed
\end{proof}

\begin{corollary}\label{cor:no-eptas}
	Let $d\ge 2$ be a fixed integer. Unless $\mathrm{FPT}=\mathrm{W[1]}$, none of 
	CCGMM($K_{m,n}$, $d$), 
	CCGMM($K_{n,n}$, $d$),
	CCGMM(Bip, $d$), 
	CCGMM($K_{n}$, $d$), 
	CCGMM($G$, $d$), and
	SECCGMM($G$, $d$) 
	admits an EPTAS, i.e. an algorithm that for every $\varepsilon>0$ computes a non-conflicting matching of size at least $(1-\varepsilon)\cdot\mathrm{OPT}$ in time $f(1/\varepsilon)\cdot|E|^{O(1)}$ for some computable function $f$. 
	Moreover, unless $\mathrm{P}=\mathrm{NP}$, none of these problems admits an FPTAS.
\end{corollary}
\begin{proof}
	By parameterizing the six problems with $k$ we obtain
	CCG$k$M($K_{m,n}$, $d$), 
	CCG$k$M($K_{n,n}$, $d$),
	CCG$k$M(Bip, $d$), 
	CCG$k$M($K_{n}$, $d$),   
	CCG$k$M($G$, $d$), and 
	SECCG$k$M($G$, $d$),
	which are W[1]-hard (Theorem~\ref{th:W1-hard}, Corollary~\ref{cor:Ps-complete} and Theorem~\ref{cl:capsules-ptas}). Hence, unless FPT=W[1], none of the six problems admits an EPTAS. 
	
	Similarly, unless P=NP, none of the problems  admits an  FPTAS.\qed	
\end{proof}

	\section{Conclusion}\label{sec:5}

We studied the problem of clearance-constrained matching in geometric settings. This means that the position of every vertex is strictly fixed in $\mathbb{R}^d$ ($d\ge 2$) and all the edges are straight-line segments. By clearance-constrained matching $M$, we mean that every pair of distinct edges $f, g\in M$ must satisfy $\dist(f,g)>e$, where $e>0$ is a predefined constant. The motivation for this problem comes from applications in fields where collisions must not occur, such as air traffic management, agent path planning, UAV path planning, and robotics. Table~\ref{tab:results-summary} summarizes the results.

As a basic problem, we take perfect or saturating matching, and for various versions we prove that it is an NP-complete problem. In this way, we introduce a sharp boundary with respect to the previous results;  for $e=0$, the problem on $K_{n,n}$ is solvable in polynomial time \citep{Atallah1985}, while $e>0$ makes the problem intractable.

Instead of a perfect matching, we can ask for a matching $M$ such that $|M|\ge k$, obtaining $k$-parameterized versions of the problem. We prove that these versions are W[1]-complete and NP-complete. 

In order to obtain  approximation results, we turn to maximization versions of the problem, where maximum clearance-constrained  matching $M$ is asked for. We prove that the planar version admits a QPTAS, and the short-edge version a PTAS. 

For future research, we state some open problems: a PTAS for the maximum matching problem in the plane, or a general version of PTAS/QPTAS  for graphs in $\mathbb{R}^d$, where $d\ge 3$. Also, other types of matchings are interesting to observe, such as a perfect/saturating matching with a minimum number of conflicting pairs.

		\begin{table}
		\centering
		\small
		\renewcommand{\arraystretch}{1.2}
		\setlength{\tabcolsep}{4pt}
		\begin{tabular}{lllll}
			\hline
			\textbf{Problem} & \textbf{Graph class} & \textbf{Target} & \textbf{Complexity / approximability} & \textbf{Param.\ $k$} \\
			\hline
			\textsc{CCGPM}($K_{n,n}$, $d$) & Complete bipartite & Perfect & NP-complete & --- \\
			\textsc{CCGSM}($K_{m,n}$, $d$) & Complete bipartite & Saturating & NP-complete  & --- \\
			\textsc{CCGPM}($K_n$, $d$) & Complete & Perfect & NP-complete  & --- \\
			\textsc{CCGPM}(Bip\,/\,$G$, $d$) & Bipartite / general & Perfect & NP-complete & --- \\
			\textsc{CCG$k$M}(any, $d$) & All of the above & Size $\ge k$ & NP-complete & W[1]-complete \\
			\hline
			\textsc{CCGMM}(any, $2$) & All of the above & Max.\ cardinality &
			\begin{tabular}[c]{@{}l@{}}NP-hard; QPTAS, not APX-hard;\\ no EPTAS, no FPTAS, PTAS open\end{tabular} & W[1]-complete \\[3pt]
			\textsc{CCGMM}(any, $d$), $d\ge 3$ & All of the above & Max.\ cardinality &
			\begin{tabular}[c]{@{}l@{}}NP-hard; no EPTAS, no FPTAS;\\ PTAS/QPTAS open\end{tabular} & W[1]-complete \\[3pt]
			\textsc{SECCGMM}($G$, $d$) & General, $\|f\|_2\le c\cdot e$ & Max.\ cardinality &
			\begin{tabular}[c]{@{}l@{}}NP-hard; PTAS;\\ no EPTAS, no FPTAS\end{tabular} & W[1]-complete \\
			\hline
		\end{tabular}
		\caption{Summary of the results for clearance-constrained matching in $\mathbb{R}^d$, $d\ge 2$ fixed.}
		\label{tab:results-summary}
	\end{table}

	%\input{7_appendix}

	% Standard natbib bibliography style (cas-model2-names requires Elsevier's .bst)
	\bibliographystyle{plainnat}
	\bibliography{mybibfile}
	
\end{document}